\documentclass[10pt,conference]{IEEEtran}
\usepackage{graphicx} %
\usepackage[colorlinks=true,urlcolor=teal,
            linkcolor=teal,citecolor=teal]{hyperref}
\usepackage{booktabs}
\usepackage{longtable}
\usepackage[table]{xcolor}
\usepackage{tabularray}
\UseTblrLibrary{booktabs}
\UseTblrLibrary{varwidth} 
\UseTblrLibrary{siunitx} 
\usepackage{newunicodechar}
\usepackage{amssymb}
\usepackage{tablefootnote} 
\usepackage{colortbl}
\usepackage{multirow}
\usepackage{amsmath}
\usepackage{hyperref}
\usepackage{mathabx}
\usepackage{xspace}
\usepackage{orcidlink}
\usepackage[most]{tcolorbox}
\tcbset{
  colback=gray!15,  %
  colframe=gray!15,
  boxrule=0pt,
  arc=0pt,
  left=6pt,
  right=6pt,
  top=6pt,
  bottom=6pt,
  enhanced
}
\usepackage{xspace}
\usepackage[most]{tcolorbox}
\tcbset{
  colback=gray!15,  %
  colframe=gray!15,
  boxrule=0pt,
  arc=0pt,
  left=6pt,
  right=6pt,
  top=6pt,
  bottom=6pt,
  enhanced
}
\usepackage{tikz}
\usetikzlibrary{arrows.meta,positioning,calc}
\usepackage{fontawesome5}

\newcommand{\etal}{\emph{et al.}\xspace}
\newcommand{\eg}{\emph{e.g.}\xspace}

\newtcolorbox{answerbox}[1][]{
  enhanced,
  colback=white,
  colframe=gray!60,
  boxrule=0.5pt,
  arc=3pt,
  left=4pt, right=4pt, top=3pt, bottom=3pt,
  boxsep=0pt,
  before skip=6pt, after skip=6pt,
  fonttitle=\bfseries,
  #1
}

\makeatletter
\newcommand{\linebreakand}{%
  \end{@IEEEauthorhalign}
  \hfill\mbox{}\par
  \mbox{}\hfill\begin{@IEEEauthorhalign}
}
\makeatother

\newcommand{\oth}{\textit{Technical University of}\\\textit{Applied Sciences Regensburg}} 
\newcommand{\othnb}{\textit{Technical University of Applied Sciences Regensburg}} 
\newcommand{\genemail}[2]{\href{#1}{#2}}
\newcommand{\siemens}{\textit{Siemens AG,}\\\textit{Foundational Technologies}}%
\DeclareUrlCommand\purl{}

\title{Beyond a Bill: Tracing, Mining and Assessing Packages in the Debian Ecosystem}

\newunicodechar{ʻ}{\textquoteleft}
\author{
\IEEEauthorblockN{Nicole Hoess\,\orcidlink{0009-0002-6194-5887}}
\IEEEauthorblockA{\oth \\ Regensburg, Germany \\ \genemail{mailto:nicole.hoess@othr.de}{nicole.hoess@othr.de}}
\and
\IEEEauthorblockN{Christoph Steiger}
\IEEEauthorblockA{
  \siemens \\ Munich, Germany \\ \hspace{-3pt}\genemail{mailto:christoph.steiger@siemens.com}{christoph.steiger@siemens.com}}
\and
\IEEEauthorblockN{Felix Moessbauer}
\IEEEauthorblockA{
  \siemens \\ Munich, Germany \\ \hspace{3pt}\genemail{mailto:felix.moessbauer@siemens.com}{felix.moessbauer@siemens.com}}
\and
\IEEEauthorblockN{Ralf Ramsauer\,\orcidlink{0009-0007-4033-8515}}
\IEEEauthorblockA{
  \oth \\Regensburg, Germany \\ \genemail{mailto:ralf.ramsauer@othr.de}{ralf.ramsauer@othr.de}}
\linebreakand
\IEEEauthorblockN{Carlos Paradis}
\IEEEauthorblockA{
  \textit{Independent Researcher} \\ Sunnyvale, USA \\ \genemail{mailto:cvas@acm.org}{cvas@acm.org}}
\and
\IEEEauthorblockN{Rick Kazman}
\IEEEauthorblockA{
  \textit{University of Hawaiʻi at Mānoa} \\ Honolulu, USA \\ \genemail{mailto:kazman@hawaii.edu}{kazman@hawaii.edu}}
\and
\IEEEauthorblockN{Wolfgang Mauerer\,\orcidlink{0000-0002-9765-8313}}
\IEEEauthorblockA{
  \othnb \\ \textit{Siemens AG, Foundational Technologies} \\ Regensburg/Munich, Germany \\ \genemail{mailto:wolfgang.mauerer@othr.de}{wolfgang.mauerer@othr.de}}
}

\date{}

\begin{document}
\bstctlcite{IEEEexample:BSTcontrol}

\maketitle

\begin{abstract}
Modern software-intensive systems are rarely built from scratch, but combine and adapt existing components. Qualities and vulnerabilities of the
sometimes hundreds of components determine many properties
of the overall system. Regulations such as the EU Cyber Resilience Act require transparency of such software supply chains through software bills of materials (SBOMs). These list deployed components, but reveal little about their development history and other properties, limiting their utility for proactive quality assurance and risk assessment, where 
socio-technical aspects are recognised as relevant factors.

We propose an SBOM analysis tool particularly relevant for industrial embedded systems that annotates SBOM dependency graphs with maintenance and quality indicators obtained
from packaging and project repositories that are rarely linked by SBOMs. We empirically analyse these indicators and combine them in a package attention score, similar to those provided by open-source and commercial risk monitoring tools, to prioritise which packages require further review scrutiny.

Across three Debian releases, we correctly trace nearly all packages to their separate packaging and project repositories. While the tool maps 91\% and 82\% of them automatically, all mappings required manual verification and refinement for reliability, limiting scalability to unseen packages. 
In our empirical analysis, code size and complexity are robustly associated with severe vulnerabilities, unlike activity and developer metrics. 
Accordingly, the combined score performs similarly to a simple rule based on vulnerability history and package size. 
We find SBOM consumption tools can support reviewers more by making package properties transparent than by anticipating vulnerabilities. Our open-source pipeline provides actionable results.
\end{abstract}


\section{Introduction}

Regulatory frameworks such as the European Cyber Resilience Act (CRA)~\cite{european_parliament_and_council_of_the_european_union_regulation_2024} require software suppliers to formally document components of software products and to manage associated security risks from development throughout the entire support period.
Many vendors develop embedded systems for diverse domains, from factory automation to critical power infrastructure, often
based on Debian. As lifecycles can span decades and
updates are costly due to certification, availability requirements and testing efforts, quality assurance before deployment is particularly important.

Software bills of materials (SBOMs) list metadata such as name, version and licence of all software components 
of a system, and find increasingly widespread use in open-source~\cite{nocera_software_2023} and organisations~\cite{hendrick_state_2022, european_union_agency_for_cybersecurity_enisa_sbom_2026}. While open-source tools such as \texttt{syft}~\cite{anchore_syft_2026} are available for SBOM \emph{generation}, practitioners and researchers repeatedly demand tools that \emph{consume} SBOMs to increase practical value~\cite{stalnaker_boms_2024}.
Such tools are expected to \emph{proactively} support quality assurance~\cite{xia_empirical_2023, williams_research_2025}, risk assessment~\cite{zahan_software_2023, european_union_agency_for_cybersecurity_enisa_sbom_2026} or identifying end-of-life components, resulting in higher compliance, more informed risk-based decision making and higher cost effectiveness~\cite{hendrick_state_2022}.
For instance, beyond retrospectively querying vulnerability databases~\cite{kishimoto_osmy_2024, anchore_grype_2026}, a tool could point developers to components deserving closer review \emph{before} potential issues arise.

However, enabling these use cases requires information beyond an SBOM, for instance on the maintainer base, commit frequency, or source code evolution, which mining software repositories offers for individual
projects~\cite{mauerer_search_2022, joblin_how_2022, paradis_socio-technical_2024, foucault_impact_2015}.
Supply chain research has begun to apply activity-related indicators to entire ecosystems~\cite{zahan_what_2022, zahan_openssf_2023, lemay_supply_2025, miller_understanding_2025, constantinou_empirical_2017}. Most of this work focuses on language ecosystems such as npm, PyPI and RubyGems~\cite{ohm_backstabbers_2020, zahan_software_2023-1, zahan_malwarebench_2024, zahan_leveraging_2025, guo_empirical_2024, tsakpinis_analyzing_2024, benedetti_impact_2025}, and does not consider vendor-built systems that feature a much higher diversity in consumed software artefacts. 
So far, only a few studies explore risks in the Debian ecosystem~\cite{champion_underproduction_2025, zerouali_multi-dimensional_2021, panter_malta_2026}, and they focus on empirical analyses rather than SBOM tooling. 

Retrieving and
reconciling package metadata is, even if it might seem
straightforward at a first glance, a major challenge across packaging ecosystems~\cite{brockmeier_trying_2026}. 
While in other packaging ecosystems~\cite{npm_npm-publish_2026, python_packaging_authority_pypa_packaging_2026, tsakpinis_analyzing_2024}, projects usually publish their own packages, additional challenges arise in the Debian ecosystem: a Debian package typically involves \emph{two} separate source repositories~\cite{debian_debian_2026, panter_malta_2026}, an \emph{upstream} repository containing the original project, which is often independent of the distribution, and a packaging \emph{downstream} repository with Debian-specific files. 
As thousands of individual repositories evolved independently over decades, there is no overarching standard, for instance on version conventions, which would allow repository states to unambiguously match the packaged version.
Therefore, linking the binary packages of a Debian system to their development history, and thus to the socio-technical properties, requires retrieving and fusing two independent development paths, which, to the best of our knowledge, has so far not been solved.

In this paper, we address this gap by proposing an analysis method and SBOM consumption tool that traces Debian packages to their development history, and by assessing which repository-level indicators help prioritise packages for vulnerability review. 
Specifically, we explore how and to what extent SBOM components can be linked to their source repositories and versions, and what literature-grounded indicators derived from these repositories reveal about the components and their vulnerabilities from a socio-technical perspective. 
We further suggest a combined \emph{package attention score} based on existing literature findings: It intends to support developers in prioritising potentially risky packages for manual review. In the empirical analysis, we evaluate this score and compare it with a much simpler rule-based approach.

Our results show that tracing Debian SBOM packages is feasible, but labour-intensive, incorporating many heuristics. For instance, across three Debian releases, we compiled a manually verified package-repository mapping for 230 packages from scraped candidates and handled almost 40 branch and tag conventions. The literature-grounded indicators describe maintenance activity, developer dynamics and code characteristics of each component well, revealing that, for example, in over 60\% of the analysed time windows, a single developer accounted for at least half of a package's commits. 
Statistical evaluation shows that the indicators relate weakly to severe vulnerabilities, with only code size and complexity showing a robust association, unlike activity and developer metrics.

In summary, we contribute (i) a method, \href{https://github.com/lfd/icse2027-sbom}{open-source tool} and reproduction package that resolves the components of an SBOM to their downstream and upstream repositories and derives literature-grounded maintenance and quality indicators based on the packaged version, (ii) an empirical analysis of how such indicators relate to one another and to known vulnerabilities in three distinct Debian releases, providing insights into
which of them are informative to assign priorities for manual inspection, and (iii) lessons learned from evaluating a single combined package attention score and a simple rule-based prioritisation to support package review.

\section{Industrial Context}\label{sec:industrial-context}

\subsection{Challenges and Motivation}

Siemens is a manufacturer of software-intensive embedded systems that are used in diverse fields such as factory automation, infrastructure, healthcare or mobility. Products are often based on embedded Linux, particularly Debian derivatives extended with company-specific components and assembled with build systems such as \texttt{Isar}~\cite{ilbers_gmbh_isar_2026}, which Siemens co-develops. As product data is confidential, we analyse the underlying Debian releases in this paper, which also makes our findings applicable beyond a single vendor.

Embedded products must operate reliably and safely over lifecycles that frequently span decades. However, these systems cannot be patched easily in the field. Operational constraints such as certifications, availability requirements and system qualification require extensive testing to ensure real-time requirements are still met after an (over-the-air) update. This raises the burden to meet high quality demands in embedded software development before deployment. 
    
Regulatory frameworks such as the EU Cyber Resilience Act (CRA, Regulation 2024/2847)~\cite{european_parliament_and_council_of_the_european_union_regulation_2024} and the US Executive Order 14028~\cite{biden_executive_2021} exacerbate this challenge by mandating greater transparency of the software composition and strengthening vulnerability monitoring and management practices, for instance throughout defined product support periods or within federal procurement contexts. While SBOMs have become essential for ensuring compliance, as reflected in guidance such as NIST SP 800-161r1~\cite{boyens_cybersecurity_2024}, their application faces several limitations, especially in embedded systems.

SBOMs are commonly generated from the development environment, typically by extracting dependency information from the system's package manager~\cite{garcia_landscape_2025}. In embedded Linux-based systems, however, components such as firmware~\cite{nyambe_short_2025}, custom C/C++ code or core IP components~\cite{safronov_unibom_2025} are often managed without standardised package management tools. This can lead to incomplete SBOMs~\cite{yu_correctness_2024} which miss critical components and thereby potential vulnerabilities~\cite{nyambe_short_2025}. The risk of incompleteness is further exacerbated by inconsistencies in which fields are populated across different tools~\cite{wang_large_2026}. To address current limitations, Siemens has developed its own MIT-licensed open-source SBOM generation tool, \texttt{debsbom}~\cite{steiger_debsbom_2026}, tailored to Debian-based Linux products.

\subsection{Vision and Requirements}

While the generated SBOMs enable compliance and \emph{retrospective} vulnerability monitoring, they provide limited support for anticipating maintenance and quality issues in components \emph{before} they manifest as vulnerabilities that affect the security and reliability of the product.

An SBOM consumption tool for supply chain oversight could monitor components and support decisions about dependency management by quantifying the current and anticipated future health of each package. Combined with the dependency relations already captured in the SBOM, this can inform trade-offs. For instance, it can show which dependencies require closer monitoring or support in terms of code contributions or funding, and which could be redeveloped in-house or excluded in the long term. More generally, it can help to minimise the size of the dependency graph. 

Realising this objective raises several interrelated methodological and technical requirements: (1) \emph{Integration of SBOMs and development repositories}. 
Packages must be reliably linked to their corresponding source code and development history, which SBOMs typically do not include.
(2) \emph{Scalability}. Indicators must be (re-)computable for hundreds to thousands of components within a reasonable amount of time (hours). (3) \emph{Generalisability across repositories}. For interpretability, the required data sources and the indicators should be unified across all packages, including an overall attention score indicating each package's review priority.

\section{Related Work}\label{sec:related-work}

\subsection{Software Bill of Materials} 

Existing work on software supply chains primarily focuses on security. Williams~\etal~\cite{williams_research_2025} survey challenges and research directions, considering three attack vectors: code of components, build system, and a human dimension. SBOMs were introduced to address supply chain attacks and improve transparency~\cite{xia_empirical_2023, wang_large_2026}. They are now becoming mandatory under EU and US regulations and are recommended by security guidelines~\cite{zahan_software_2023, williams_research_2025, lemay_supply_2025}. An SBOM is a formal inventory of all components used in a software system with metadata such as licences and versions~\cite{nocera_software_2023, wang_large_2026}. The most widely adopted standard SBOM formats are Software Package Data eXchange (SPDX) and CycloneDX~\cite{xia_empirical_2023}. Tools building on these standards generally either \emph{generate} or \emph{consume} SBOMs to support use cases such as vulnerability management and licence compliance checks~\cite{garcia_landscape_2025, zahan_software_2023}. While SBOM generation tools such as syft~\cite{anchore_syft_2026} and LiPSBOMaker~\cite{qiu_lipsbomaker_2025} are becoming more sophisticated, studies highlight a lack of SBOM consumption tools~\cite{williams_research_2025}. This gap leaves practitioners questioning the value of SBOMs~\cite{stalnaker_boms_2024} and opportunities to turn data into action~\cite{xia_empirical_2023, zahan_software_2023}.

\subsection{The Debian Ecosystem}

In other ecosystems such as npm and PyPI, a software project typically publishes its own package~\cite{npm_npm-publish_2026, python_packaging_authority_pypa_packaging_2026} and in most cases, the registry metadata directly references the source repository~\cite{tsakpinis_analyzing_2024}. 
In contrast, Debian packaging is more complex: the original distribution-agnostic~\cite{tang_towards_2023} project maintained by an \emph{upstream} author is packaged by a Debian maintainer~\cite{debian_debian_2026} in a separate packaging (\emph{downstream}) repository, which may extend the upstream version by Debian-specific revisions and patches.
Debian also distinguishes between \emph{source} and \emph{binary} packages: software is packaged as a source package, from which one or more binary packages, possibly with different names, are built and installed on a system~\cite{debian_policy_2026}.

Debian's \emph{Reproducible Builds} effort~\cite{debian_reproducible_2026} aims to ensure
that rebuilding a source package yields a bit-identical binary. However, as the source package is a snapshot of the code, without upstream and downstream repositories, the development history behind it is not traceable. Such traceability could reveal whether a package is still actively maintained in both upstream and downstream, allowing the community to detect packages at risk of becoming orphaned or vulnerable.

Reconciling package metadata to enable traceability, generate SBOMs and manage vulnerabilities is a known challenge within the Linux ecosystem, as each package manager expresses similar information differently. A dedicated package metadata working group was formed within the Community Health Analytics in Open Source Software (CHAOSS) project
to document these gaps, and the SBOM requirements of the CRA may increase the pressure to close them~\cite{brockmeier_trying_2026}. 
Prior research also addressed parts of the issue. MALTA~\cite{panter_malta_2026}
links Debian packages to upstream repositories to detect software
abandonment, but, as the authors note, only considers GitHub-hosted repositories, which cover about 40\% of Debian's source packages, and publishes a dataset rather than a linking tool. As naming conventions required for matching shipped package versions to their upstream and downstream vary greatly within and across repositories, practitioners still face the challenge of analysing Debian SBOMs end-to-end.

\subsection{Software Supply Chain Risk Management}

Beyond individual ecosystems, research on software supply chains has proposed tools such as Grype~\cite{anchore_grype_2026} and Osmy~\cite{kishimoto_osmy_2024}, which consume SBOMs to automatically query vulnerability databases and perform file integrity checks for all components. Zahan proposed a software supply chain risk assessment framework~\cite{zahan_software_2023}, building on identified weak-link indicators based on maintainer activity and installation scripts in the npm ecosystem~\cite{zahan_what_2022}, and an evaluation of the OpenSSF Scorecard~\cite{ossf_openssf_2026} practices for security assessment and vulnerability prediction in the npm and PyPI ecosystems~\cite{zahan_openssf_2023, zahan_software_2023-1}. Similarly, other works assess the susceptibility to
infiltration~\cite{lemay_supply_2025} and maintainability
risks~\cite{bi_assessing_2024} based on repository activity. Others investigate the impact of vulnerabilities~\cite{kumar_comprehensive_2024}, patterns of supply chain attacks~\cite{ladisa_sok_2023}, methods to avoid~\cite{hamer_closing_2026} and detect them~\cite{ohm_sok_2023} or malicious packages~\cite{zahan_leveraging_2025}, or contribute empirical analyses~\cite{guo_empirical_2024} and curated datasets~\cite{ohm_backstabbers_2020, zahan_malwarebench_2024}.

\subsection{Project Risk Management}

Risk management is widely studied on a project level, for instance based on code complexity~\cite{mccabe_complexity_1976}, maintainability~\cite{iftikhar_tertiary_2024}, or architectural quality~\cite{pisch_m-score_2024}. Studies contribute datasets~\cite{sharma_qscored_2021}, detection methods~\cite{malhotra_dir-smote_2026} and prediction approaches for issues~\cite{kamei_large-scale_2013}, development and maintenance efforts~\cite{zampetti_downside_2024} or overall project success~\cite{joblin_how_2022}. To identify actionable factors for risk management, relationships between quality attributes and other factors~\cite{giamattei_causal_2025}, including process-related information such as developer collaboration~\cite{paradis_socio-technical_2024}, communication~\cite{mauerer_search_2022}, or code review practices~\cite{zahan_software_2023-1} have been explored. Developer community health is a known success factor, with developer turnover frequently identified as relevant risk~\cite{foucault_impact_2015, rigby_quantifying_2016, constantinou_empirical_2017, fan_core_2025}. Scientific models~\cite{jamieson_predicting_2024, qin_who_2025} and industrial tools such as the \emph{Bus Factor Explorer}~\cite{klimov_bus_2023} or the \emph{Bitergia Risk Radar}~\cite{lawson_what_2025} therefore aim to anticipate and mitigate it.

\subsection{Vulnerability Prediction}

Vulnerability prediction aims to identify the parts of a software system most likely to contain vulnerabilities. Most prior work targets individual projects, evaluating the predictive power of metrics related to churn, complexity, developer activity~\cite{zimmermann_searching_2010, shin_evaluating_2011}, code coverage, binary dependencies~\cite{zimmermann_searching_2010}, include and function call patterns~\cite{neuhaus_predicting_2007}, or the influence of architectural anti-patterns~\cite{feng_towards_2016}.
Recent approaches apply deep learning and large language models to detect vulnerable code~\cite{zhou_large_2025}, but their performance drops substantially under realistic evaluation conditions~\cite{ding_vulnerability_2025, nguyen_toward_2025}. 
Limitations in reliability and explainability, as well as the cost to analyse entire supply chains currently discourage their use for SBOMs. 
As vulnerabilities are rare, class imbalance is a major challenge, which non-customised standard techniques cannot overcome~\cite{nguyen_toward_2025}. 
Recent work also emphasises the importance of accurate labels~\cite{ding_vulnerability_2025, paramitha_todays_2025}, for instance preventing look-ahead bias, as labels change when new vulnerabilities are discovered~\cite{paramitha_todays_2025}.

\subsection{Gaps in the State-of-the-Art} 

Prior work on software supply chain risks mainly focused on high-level language ecosystems such as npm, PyPI and RubyGems~\cite{garcia_landscape_2025, zahan_malwarebench_2024, zahan_what_2022, zahan_software_2023-1, ohm_backstabbers_2020, zahan_openssf_2023, lemay_supply_2025}. Individual studies investigated specific risks such as underproduction~\cite{champion_underproduction_2025}, outdatedness~\cite{zerouali_multi-dimensional_2021} and abandonment~\cite{panter_malta_2026} in the Debian ecosystem, but software composition analysis (SCA) tooling 
and broader empirical investigations remain limited. 
This particularly affects embedded systems, which typically obtain their components through Linux distributions such as Debian rather than from language-specific package managers. As distributions may package and version components independently of their original projects, metrics and methods designed for and evaluated in other ecosystems may not transfer directly. The OpenSSF Scorecard~\cite{ossf_openssf_2026} illustrates this concern. While its usefulness has been demonstrated in npm and PyPI~\cite{zahan_openssf_2023, zahan_software_2023-1}, many of its checks target GitHub-native workflows (e.g. branch protection, workflow permissions) which lack a corresponding counterpart in Debian's Salsa repositories. Code review practices and maintenance frequency may also differ in long-established Debian packages. Additionally, code-level metrics such as complexity have not yet been integrated in supply chain risk assessment. Since vulnerabilities and quality issues originate at the code level, they could support informed trade-offs and actions in dependency management.

\begin{figure*}
    \centering
    \input{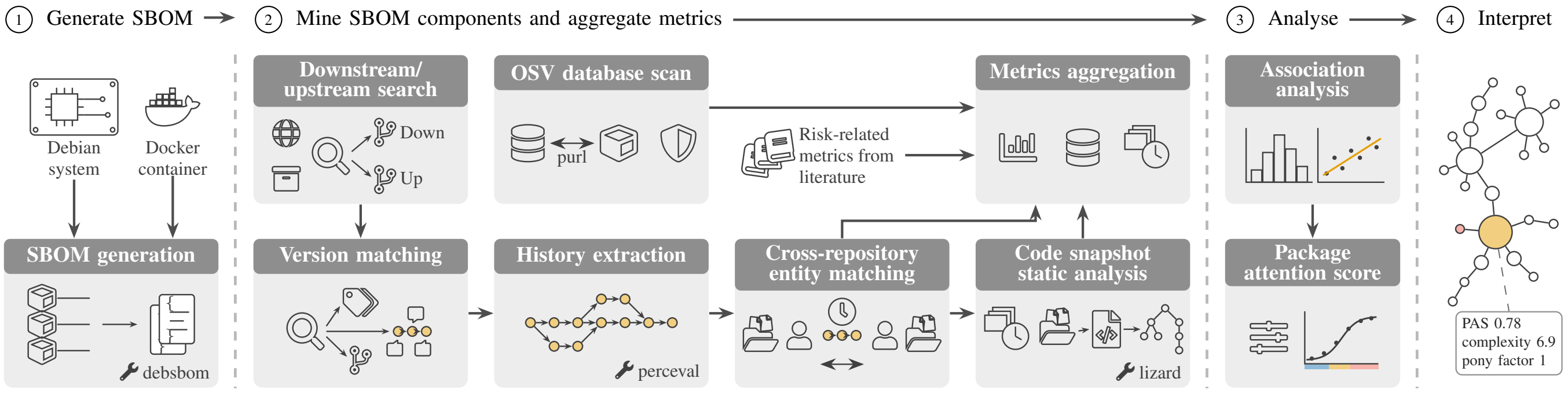}
    \caption{Mining and analysis pipeline for Debian SBOMs: For each SBOM package, downstream packaging and upstream repository are traced and matched with their respective version to then calculate indicators that serve as covariates for a combined package attention score. An interactive annotated graph supports developers in package review.}
    \label{fig:method}
\end{figure*}

\section{Methodology}\label{sec:method}

Our goal is to consolidate and extend fragmented approaches into a single SBOM analysis pipeline for Debian-based software supply chains and determine possible limitations. Fig.~\ref{fig:method} provides an overview of our pipeline, with which we address our research questions:

\textbf{RQ1}: To what extent can packages in a Debian-based SBOM be linked to their corresponding source code repositories and matching code versions, and what are its limitations?

\textbf{RQ2}: What can indicators derived from the resolved repositories reveal about a Debian-based software supply chain?

\begin{itemize}
    \item \textbf{RQ2a}: How do maintenance and quality characteristics relate to each other and to severe vulnerabilities?
    \item \textbf{RQ2b}: Can a combined attention score help in prioritising components for review, compared to a simple rule?
\end{itemize}

\subsection{SBOM Mining Tool Design}

\subsubsection{SBOM Parsing} Our pipeline consumes SBOMs 
generated by Siemens' \texttt{debsbom} tool~\cite{steiger_debsbom_2026}, which relies on Debian's advanced package tool (\texttt{apt}) to collect metadata. The tool can be applied to Debian-based Docker containers and directly to embedded systems to list and link packages through SBOM relations.
We represent these in the Software Package Data Exchange 
(SPDX) format to ensure SBOMs from other tools (\eg,~\texttt{syft}) can also be processed.

\subsubsection{Repository Tracking} 

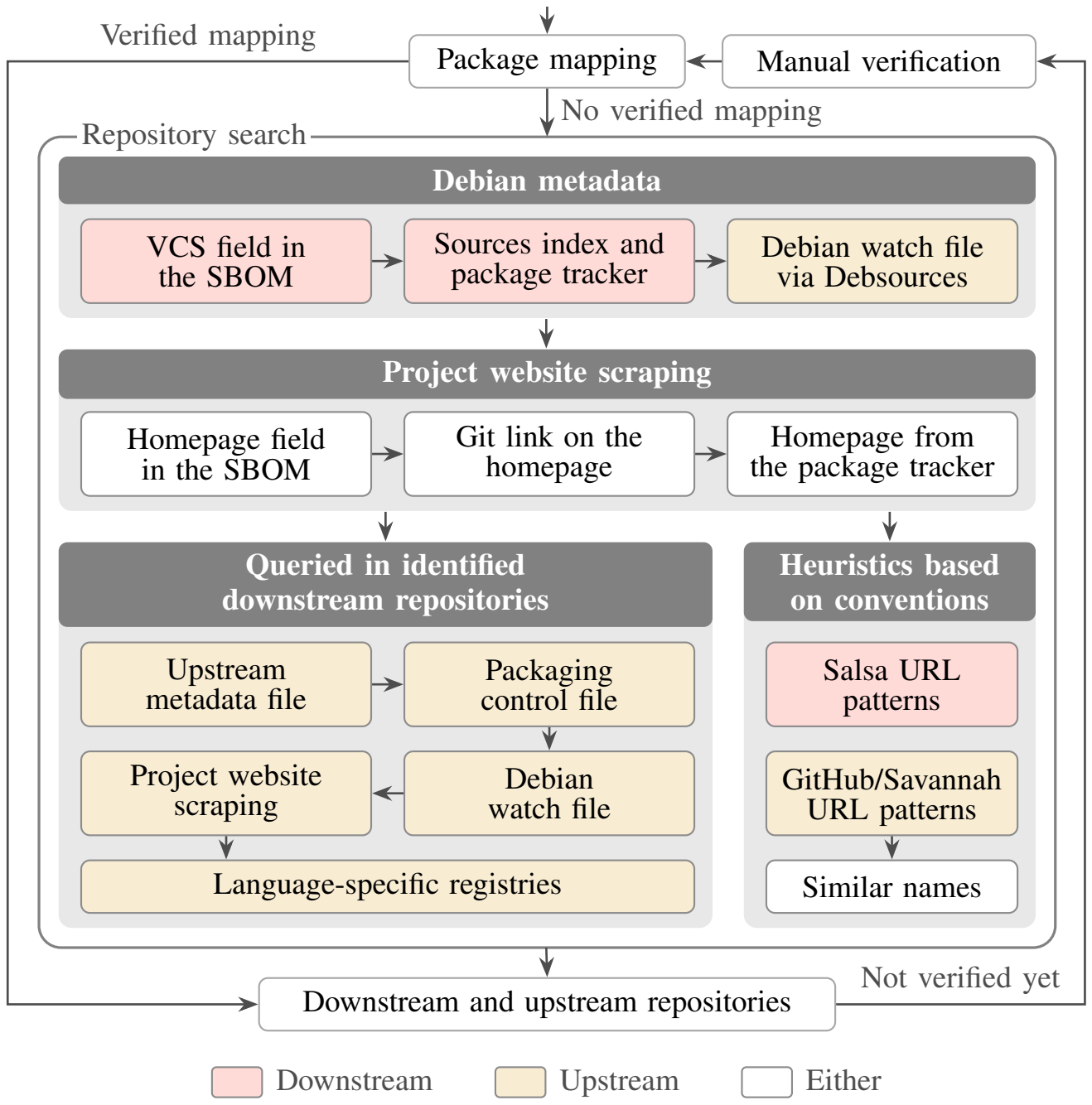
\begin{figure}
    \centering
    \providecolor{lfd2light}{HTML}{F8ECD3}%
\providecolor{lfd3dark}{HTML}{818181}%
\providecolor{lfd3light}{HTML}{E8E8E8}%
\providecolor{lfd6light}{HTML}{FFDBD8}%
\colorlet{pillgray}{lfd3dark}%
\colorlet{panelgray}{lfd3light}%
\colorlet{downcol}{lfd6light}%
\colorlet{upcol}{lfd2light}%
\begin{tikzpicture}[
  >={Stealth[length=1.6mm]},
  font=\scriptsize,
  pill/.style    = {rectangle, rounded corners=2pt, fill=pillgray,
                    text=white, font=\bfseries\scriptsize,
                    align=center, inner sep=2.5pt, minimum height=\pillh cm,
                    anchor=north west},
  panel/.style   = {rounded corners=3pt, fill=panelgray, draw=none,
                    anchor=north west},
  box/.style     = {rectangle, rounded corners=2pt, draw=black!45,
                    line width=0.4pt, fill=white, align=center,
                    font=\scriptsize\linespread{0.85}\selectfont,
                    inner sep=2.5pt, anchor=north west},
  down/.style    = {box, fill=downcol},
  up/.style      = {box, fill=upcol},
  io/.style      = {box, draw=pillgray!70},
  lbl/.style     = {text=black!70, inner sep=1pt},
  arr/.style     = {->, black!70, line width=0.5pt},
  boundary/.style= {draw=pillgray, line width=0.6pt, rounded corners=5pt},
  swatch/.style  = {rectangle, rounded corners=1pt, draw=black!45,
                    line width=0.4pt, minimum width=0.4cm,
                    minimum height=0.24cm, inner sep=0pt, anchor=west},
]

\def\leftx{0}        %
\def\rightx{8.6}     %
\def\panelx{0.4}     %
\def\panelw{7.8}     %
\def\bmargin{0.15}   %
\def\boxw{2.28}      %
\def\boxgap{0.3}     %
\def\rowgap{0.2}     %
\def\boxh{0.67}      %
\def\lineh{0.42}     %
\def\pillh{0.38}     %
\def\pad{0.12}       %
\def\stagegap{0.25}  %
\pgfmathsetmacro{\midx}{\panelx+0.5*\panelw}
\pgfmathsetmacro{\panelr}{\panelx+\panelw}
\pgfmathsetmacro{\boxm}{0.5*(\panelw-3*\boxw-2*\boxgap)}

\pgfmathsetmacro{\cola}{\panelx+\boxm}
\pgfmathsetmacro{\colb}{\cola+\boxw+\boxgap}
\pgfmathsetmacro{\colc}{\colb+\boxw+\boxgap}

\pgfmathsetmacro{\leftw}{2*\boxm+2*\boxw+\boxgap}
\pgfmathsetmacro{\rightw}{\panelw-\stagegap-\leftw}
\pgfmathsetmacro{\rightpx}{\panelx+\leftw+\stagegap}
\pgfmathsetmacro{\halfboxw}{\boxw}
\pgfmathsetmacro{\rightboxw}{\rightw-2*\boxm}

\newcommand{\stage}[6]{%
  \node[panel, minimum width=#4cm, minimum height=#5cm]
    (#1) at (#2,#3) {};
  \node[pill, minimum width=#4cm] (l-#1) at (#1.north west) {#6};}
\newcommand{\bx}[6]{%
  \node[#1, text width=\boxw cm-4pt, minimum height=#5cm]
    (#2) at (#3,#4) {#6};}
\newcommand{\sx}[7]{%
  \node[#1, text width=#5cm-4pt, minimum height=#6cm]
    (#2) at (#3,#4) {#7};}

\node[io, text width=2.2cm-5pt, minimum height=\lineh cm]
  (dataset) at (\midx-1.1,0) {Package mapping};
\node[io, text width=2.5cm-5pt, minimum height=\lineh cm]
  (manual) at (\panelr-2.5,0) {Manual verification};
\draw[arr] (manual.west) -- (dataset.east);
\draw[arr] ($(dataset.north)+(0,0.22)$) -- (dataset.north);

\pgfmathsetmacro{\ya}{-\lineh-0.4-\bmargin}
\pgfmathsetmacro{\ha}{\pillh+2*\pad+\boxh}
\stage{s1}{\panelx}{\ya}{\panelw}{\ha}{Debian metadata}
\pgfmathsetmacro{\yb}{\ya-\pillh-\pad}
\bx{down}{vcs}{\cola}{\yb}{\boxh}{VCS field in the SBOM}
\bx{down}{sources}{\colb}{\yb}{\boxh}{Sources index and package tracker}
\bx{up}{watch1}{\colc}{\yb}{\boxh}{Debian watch file via Debsources}
\draw[arr] (vcs.east) -- (sources.west);
\draw[arr] (sources.east) -- (watch1.west);

\pgfmathsetmacro{\ya}{\ya-\ha-\stagegap}
\pgfmathsetmacro{\ha}{\pillh+2*\pad+\boxh}
\stage{s2}{\panelx}{\ya}{\panelw}{\ha}{Project website scraping}
\pgfmathsetmacro{\yb}{\ya-\pillh-\pad}
\bx{box}{homepage}{\cola}{\yb}{\boxh}{Homepage field in the SBOM}
\bx{box}{gitlink}{\colb}{\yb}{\boxh}{Git link on the homepage}
\bx{box}{trackerhome}{\colc}{\yb}{\boxh}{Homepage from the package tracker}
\draw[arr] (homepage.east) -- (gitlink.west);
\draw[arr] (gitlink.east) -- (trackerhome.west);

\pgfmathsetmacro{\ya}{\ya-\ha-\stagegap}
\pgfmathsetmacro{\pillhtwo}{\pillh+0.3}
\pgfmathsetmacro{\ha}{\pillhtwo+2*\pad+2*\boxh+\lineh+2*\rowgap}
\stage{s3}{\panelx}{\ya}{\leftw}{\ha}{Queried in identified\\downstream repositories}
\stage{s4}{\rightpx}{\ya}{\rightw}{\ha}{Heuristics based\\on conventions}

\pgfmathsetmacro{\yb}{\ya-\pillhtwo-\pad}
\pgfmathsetmacro{\yc}{\yb-\boxh-\rowgap}
\pgfmathsetmacro{\yd}{\yc-\boxh-\rowgap}

\pgfmathsetmacro{\xl}{\panelx+\boxm}
\pgfmathsetmacro{\xm}{\xl+\halfboxw+\boxgap}
\pgfmathsetmacro{\fullboxw}{2*\halfboxw+\boxgap}
\sx{up}{metadata}{\xl}{\yb}{\halfboxw}{\boxh}{Upstream\\metadata file}
\sx{up}{control}{\xm}{\yb}{\halfboxw}{\boxh}{Packaging\\control file}
\sx{up}{watch2}{\xm}{\yc}{\halfboxw}{\boxh}{Debian\\watch file}
\sx{up}{scraping}{\xl}{\yc}{\halfboxw}{\boxh}{Project website\\scraping}
\sx{up}{registry}{\xl}{\yd}{\fullboxw}{\lineh}{Language-specific registries}
\draw[arr] (metadata.east) -- (control.west);
\draw[arr] (control.south) -- (watch2.north);
\draw[arr] (watch2.west) -- (scraping.east);
\draw[arr] (scraping.south) -- (scraping.south |- registry.north);

\pgfmathsetmacro{\xr}{\rightpx+\boxm}
\sx{down}{salsa}{\xr}{\yb}{\rightboxw}{\boxh}{}
\sx{up}{github}{\xr}{\yc}{\rightboxw}{\boxh}{}
\node[align=center, font=\scriptsize\linespread{0.85}\selectfont,
      inner sep=0pt] at ($(salsa.center)+(0,-0.03)$) {Salsa URL\\patterns};
\node[align=center, font=\scriptsize\linespread{0.85}\selectfont,
      inner sep=0pt] at ($(github.center)+(0,-0.03)$) {GitHub/Savannah\\URL patterns};
\sx{box}{similar}{\xr}{\yd}{\rightboxw}{\lineh}{Similar names}
\draw[arr] (github.south) -- (similar.north);

\coordinate (b-nw) at ($(s1.north west)+(-\bmargin,\bmargin)$);
\coordinate (b-se) at ($(s4.south east)+(\bmargin,-\bmargin)$);
\draw[boundary] (b-nw) rectangle (b-se);
\node[lbl, fill=white, anchor=west] at ($(b-nw)+(0.3,0)$) {Repository search};

\pgfmathsetmacro{\yo}{\ya-\ha-\bmargin-\stagegap}
\node[io, text width=4.6cm-5pt, minimum height=\lineh cm]
  (out) at (\midx-2.3,\yo) {Downstream and upstream repositories};

\draw[arr] (dataset.south) -- node[lbl, right=2pt] {No verified mapping}
  (dataset.south |- b-nw);
\draw[arr] (\midx,0 |- s1.south) -- (\midx,0 |- s2.north);
\draw[arr] (s3.north |- s2.south) -- (s3.north);
\draw[arr] (s4.north |- s2.south) -- (s4.north);

\draw[arr] (\midx,0 |- b-se) -- (out.north);

\draw[arr] (dataset.west) -- node[lbl, above=1pt] {Verified mapping}
  (\leftx,0 |- dataset.west) -- (\leftx,0 |- out.west) -- (out.west);

\draw[arr] (out.east) -- node[lbl, above=1pt] {Not verified yet}
  (\rightx,0 |- out.east) -- (\rightx,0 |- manual.east) -- (manual.east);

\pgfmathsetmacro{\yl}{\yo-\lineh-0.25}
\newcommand{\legsw}[1]{\tikz[baseline=-0.55ex]\node[swatch, fill=#1, anchor=center]{};}
\node[lbl, anchor=north] at (\midx,\yl)
  {\legsw{downcol}\hspace{3pt}Downstream\qquad
   \legsw{upcol}\hspace{3pt}Upstream\qquad
   \legsw{white}\hspace{3pt}Either};

\end{tikzpicture}
    \caption{Pipeline to trace packaging (downstream) and original project (upstream) repositories of a Debian package.}
    \label{fig:tracking}
\end{figure}

While SBOMs provide a field for the version-control system (VCS) URL (\eg, \texttt{vcs} in SPDX), we find this field to be rarely populated by SBOM generation tools, including \texttt{debsbom}. Where given, it is derived from Debian's metadata and refers to the downstream packaging repository, mostly hosted on Salsa, Debian's GitLab instance, leaving the upstream repository unresolved.
Instead, SBOMs mostly rely on the package URL (PURL) that provides no code history. Some tools (\eg,~\texttt{syft}) add the name of the Debian source package as an \texttt{upstream} qualifier, for instance \purl{pkg:deb/debian/login@4.8.1?upstream=shadow}, where
\emph{upstream}, contrary to Debian terminology, refers to the original project. Both fields thus fit when a package originates from a single project repository (\eg,~npm or PyPI), but do not suit the split packaging process of Debian.

To reconstruct both links, we follow the multi-step process shown in Fig.~\ref{fig:tracking}. 
Repository URLs are first extracted from VCS references in the SBOM, where available, and otherwise from the \texttt{Vcs-Git} field in Debian's Sources index, which is also one of the data sources of the Debian package tracker.
This field, however, is partially missing and in some cases points to a wrong or outdated repository, requiring manual post-processing.
For source packages, the pipeline then checks the \texttt{debian/watch} file in the \emph{Debsources} code browser, which documents where new upstream releases are hosted and may reveal the upstream repository.

For the remaining packages, the \texttt{Homepage} fields in the SBOM and package tracker are scraped.\footnote{As project websites may link to either repository, URLs are classified into downstream and upstream by regular expressions. If none yields a repository, we query common URL patterns and package name variants on known hosts.}
Downstream repositories are also searched for upstream links.\footnote{Several conventions exist, notably the \texttt{debian/\hspace{0mm}upstream/\hspace{0mm}metadata} file~\cite{debian_dep-12_2025}. As many packages do not follow this convention, we also evaluate \texttt{debian/control} and \texttt{debian/watch} to scrape homepages.}

Monorepositories (\eg, \texttt{debcargo-conf}) 
manage numerous packages in separate directories of the same packaging repository. Unlike other shared repositories (\eg, \texttt{util-linux}), from which multiple packages are built from the same project, each directory in a monorepository represents an independent project with an own upstream. To retrieve their URLs, the Rust package registry (crates.io) is queried with the corresponding directory names.

Owing to the heuristic nature of this pipeline, all mappings were pre-evaluated with an LLM (Claude Opus 5.1) and then manually verified. The final result is stored in a package mapping file used by our tool. The verification also covered missing links, which can legitimately be absent for Debian-specific packages, such as the packaging tool \texttt{dpkg}, or packages built directly from the upstream repository without a dedicated packaging repository, such as \texttt{coreutils}.

\subsubsection{Version Matching} 

After mapping packages to their repositories, it must be ensured that the checked-out repository state corresponds to the package version documented in the SBOM. 
However, naming conventions vary across and within downstream and upstream repositories: overall, we iteratively identified almost 40 conventions, with selected examples listed in Table~\ref{tab:version-conventions}. 
In addition, the precise package version from the PURL rarely corresponds exactly to one of the branch and tag names. The pipeline therefore applies several normalisation heuristics, shown in Table~\ref{tab:version-normalisation}, to derive the closest matching version candidate for subsequent analysis.
In the \texttt{debcargo-conf} monorepository, versions are not documented in tags or branches, but only irregularly mentioned in commit messages, from which we extract them with regular expressions. 
If no candidate matching the package version could be identified, we deliberately skip repositories instead of analysing default checkouts with high uncertainty.

\begin{table}[t]
  \caption{Selected version naming conventions in downstream and upstream tags, branches and commit messages.}
  \label{tab:version-conventions}
  \footnotesize
      \begin{tblr}{colspec={Xl},
                colsep=2.9pt,rowsep=0.6pt,
                row{odd}={bg=gray!15},
                row{1}={bg=white,fg=black}}
        \toprule
        Naming convention & Example \\ \midrule
        Packaging tag & \texttt{debian/2.39.3-10} \\
        \quad with epoch encoded & \texttt{debian/1\%2.39.3-10} \\
        \quad with package name & \texttt{debian/git-2.39.3-10} \\
        Debian version as tag & \texttt{2.39.3-10} \\
        Upstream version as tag & \texttt{2.39.3} \\
        Upstream version, prefixed & \texttt{v2.39.3} \\
        Upstream version, name-prefixed & \texttt{git-2.39.3} \\
        Release branch & \texttt{release/2.39.3} \\
        \quad with a sub-branch & \texttt{release/2.39.3/master} \\
        \quad of the stable series & \texttt{stable/2.39.3} \\
        Underscored release tag & \texttt{R\_2\_39\_3} \\
        Word-prefixed tag & \texttt{version-2.39.3} \\
        Patch level only & \texttt{t3} \\
        Project-specific tag & \texttt{OpenSSL\_3\_0\_14} \\
        Commit message mention only & \texttt{update to 2.39.3} \\
        \bottomrule
  \end{tblr}

\end{table}

\begin{table}[t]
  \caption{Heuristics to derive candidate tag and branch names from the package version in the SBOM.}
  \label{tab:version-normalisation}
  \footnotesize
      \begin{tblr}{colspec={Xll},
                colsep=2.9pt,rowsep=0.6pt,
                row{odd}={bg=gray!15},
                row{1}={bg=white,fg=black}}
        \toprule
        Normalisation & Version & Candidate \\ \midrule
        Remove epoch & \texttt{1:2.39.3-10} & \texttt{2.39.3-10} \\
        Remove Debian revision & \texttt{2.39.3-10} & \texttt{2.39.3} \\
        Remove binary NMU suffix & \texttt{3.0.6-7+b1} & \texttt{3.0.6-7} \\
        Remove repacking suffix & \texttt{1.3+dfsg-2} & \texttt{1.3} \\
        Remove stable update suffix & \texttt{2.4.62-1+deb13u1} & \texttt{2.4.62-1} \\
        Resolve \texttt{really} marker & \texttt{1.4.5really1.4.4-2} & \texttt{1.4.4-2} \\
        Substitute separators & \texttt{2.39.3} & \texttt{2\_39\_3} \\
        Strip leading zeros & \texttt{1.02.3} & \texttt{1.2.3} \\
        Zero-pad components & \texttt{1.2.3} & \texttt{01.02.03} \\
        Generalise patch level & \texttt{2.39.3} & \texttt{2.39.x} \\
        \bottomrule
  \end{tblr}

\end{table}

\subsubsection{VCS History Extraction and Matching} Identified repositories are cloned locally before extracting relevant parts of the commit history with \texttt{Perceval}~\cite{duenas_perceval_2018}. 
Developers are matched across downstream and upstream repositories by (a) identical full name and e-mail address, (b) identical e-mail address, (c) identical GitHub username in no-reply address, or (d) identical full name.
Similarly, commits are deduplicated and files merged across repositories. If the downstream repository contains Debian-specific code adjustments, these file states are prioritised over those of the upstream project.

\subsubsection{Static Analysis of Repository Snapshots} To keep analysis time tractable, we limit static code analyses to selected snapshots: one at the checked-out version and one at the end of each configurable time interval before it. 
\texttt{lizard}~\cite{yin_lizard_2026} computes code size and complexity metrics (for C/C++, Rust, Python, Perl, shell scripts, \dots).
Results are subsequently merged across upstream and downstream repositories, with downstream file states again prioritised over upstream ones.

\subsubsection{Metrics} 
We curated a \href{https://lfd.github.io/icse2027-sbom.github.io/metrics/}{catalogue} of repository metrics and implemented 36 in three categories: maintenance activity, developer base dynamics and code characteristics. Metrics and aggregation time window can be individually selected.

\subsubsection{Vulnerability Scan}

We query the Open Source Vulnerability (OSV) database~\cite{google_osvdev_2026}, classifying each vulnerability by its Common Vulnerability Scoring System (CVSS) rating, using CVSS-4.0~\cite{first_common_2023} where available and CVSS-3~\cite{first_common_2019} otherwise. We consider vulnerabilities \emph{severe} if their CVSS score falls into the \emph{high} (7.0--8.9) or \emph{critical} (9.0--10.0) range.
Since the OSV database records Debian vulnerabilities only for source packages, queries for binary packages in an SBOM would miss them.
We attribute vulnerabilities to all packages built from the same repositories to cover all potentially affected packages. 

\subsubsection{Graph Annotation} 

Finally, the pipeline annotates the SBOM dependency graph from \texttt{debsbom}~\cite{steiger_debsbom_2026} with the metrics and an attention score and level per package, assigned either by a fitted score or by a rule based on past vulnerabilities and package size. An interactive graph (designed to assist human expert evaluation) highlights review priorities and summarises metrics information.

\subsection{Empirical Analysis}

\subsubsection{Metrics Selection}
We select two representative metrics per category from our \href{https://lfd.github.io/icse2027-sbom.github.io/metrics/}{catalogue} and aggregate them in time windows $t$ of six months~--~a well established choice for time-resolved approaches~\cite{Meneely:2011}~--~for the empirical analysis:

\textbf{Churn per function}~\cite{shin_evaluating_2011, gote_big_2022, mauerer_search_2022, paradis_socio-technical_2024, iftikhar_tertiary_2024} (activity): Added and deleted lines during $t$, normalised by number of functions at the end of $t$;
\textbf{Corrective ratio}~\cite{iftikhar_tertiary_2024, bogner_type_2022, foucault_impact_2015} (activity): Share of commits during $t$, which mention one of the corrective keywords \emph{bug, fix, error, fail, problem} or \emph{wrong}~\cite{rosen_commit_2015} in their summary, indicating a fix of the code or packaging;
\textbf{Pony factor}~\cite{canas-diaz_pony_2022} (developers): Smallest number of developers who together authored at least 50\% of all non-merge commits during $t$, as an efficient approximation of the bus factor~\cite{cosentino_assessing_2015, jabrayilzade_bus_2022, klimov_bus_2023}, without code ownership analysis;
\textbf{Newcomer ratio}~\cite{foucault_impact_2015, jamieson_predicting_2024, constantinou_empirical_2017} (developers): Share of developers active in the upstream or downstream repository during $t$, who had not contributed to either repository before;
\textbf{Lines of code (LOC)}~\cite{shin_evaluating_2011, gote_big_2022, sharma_qscored_2021, kharma_security_2026} (code): Total number of source code lines in the project snapshot at the end of $t$;
\textbf{Cyclomatic complexity (CyC) per function}~\cite{mccabe_complexity_1976, shin_evaluating_2011, kharma_security_2026, malhotra_dir-smote_2026} (code): Average cyclomatic complexity per function at the end of $t$.

We analyse three Debian releases~--~Bullseye, Bookworm and Trixie~--~over the release cycle of two years.

\subsubsection{Association analysis}

We quantitatively and qualitatively inspect distributions of metrics across releases as an initial characterisation of the packages. As severe vulnerabilities are determined from the PURL and concern the whole package, we relate vulnerabilities to the repository metrics by averaging each metric over all observed time windows of a release, to cover the two years of pre-release history.
Spearman's rank correlation is used as overview of how the metrics relate to each other and to severe vulnerabilities.

For an in-depth investigation, we fit logistic regression models on all six standardised metrics to estimate the sign and magnitude of each metric's association with a package being severely vulnerable.
The \emph{multivariate} model, pooled over all releases, constitutes the combined package attention score, which is intended to indicate the priority to review a package during quality assurance. The \emph{univariate} models of each individual metric serve as plausibility checks and may reveal effects suppressed in the multivariate model. Models fitted per release additionally show whether an association holds in all releases. To indicate the sampling variability of the estimated coefficients, we repeatedly refit all models on 500 cluster-bootstrap samples, each drawn by resampling repository and directory combinations, and report the resulting 95\% confidence intervals alongside point estimates.

\subsubsection{Evaluation of Prioritisation}

As severely vulnerable packages are rare, conventional classification metrics would rest on few positive samples, while a field evaluation would require years of precisely tracked review decisions. 
Therefore, we adopt an evaluation technique from defect prediction~\cite{kamei_large-scale_2013}, which considers the review effort needed to find a certain share of affected packages. 
We simulate a review by ranking all packages of a release by package attention score, and measure the share of severely vulnerable packages among the first $k$. We fit the score for a release on the preceding ones,
and compare the ranking to (i) a random baseline and (ii) the simple rule prioritising packages with severe vulnerabilities in the previous release, followed by the largest quarter of packages by LOC.
For prioritising packages, both score and rule only consider vulnerabilities of prior releases known before the snapshot of the ranked release under evaluation, while the ranked release itself is labelled with all vulnerabilities recorded in the OSV database at the time of analysis.

\section{Results}\label{sec:results}

We now report results from tracing SBOM packages to repositories and versions (RQ1), and from empirically evaluating the derived indicators (RQ2a) and the combined attention score (RQ2b) across three Debian releases.

\subsection{Resolution of Packages to Repositories}

Table~\ref{tab:release-stats} overviews packages in the three releases' SBOMs. Almost all packages (100\% of Trixie and Bookworm, 98.78\% of Bullseye) could be resolved to at least one repository. 

\begin{table}[htbp]
  \caption{Packages of the analysed SBOMs, with traced repositories and directories, matched versions, and analysed units.}
  \label{tab:release-stats}
  \centering
  \footnotesize
    \begin{tblr}{colspec={lrrr|rrrr|rrr|rrr},
                colsep=2.1pt,rowsep=0.6pt,
                row{odd}={bg=gray!15},
                row{1}={bg=white,fg=black}}
        \toprule
        Release & \rotatebox{90}{Packages} & \rotatebox{90}{Source} & \rotatebox{90}{Binary} & \rotatebox{90}{Resolved} & \rotatebox{90}{Downstream} & \rotatebox{90}{Upstream} & \rotatebox{90}{Directory} & \rotatebox{90}{Down. version} & \rotatebox{90}{Up. version} & \rotatebox{90}{Dir. version} & \rotatebox{90}{Analysed} & \rotatebox{90}{Units} & \rotatebox{90}{Affected} \\ \midrule
        Bullseye & 164 & 68 & 96 & 162 & 152 & 135 & 0 & 151 & 116 & 0 & 161 & 66 & 26 \\
        Bookworm & 151 & 63 & 88 & 151 & 141 & 124 & 0 & 140 & 108 & 0 & 150 & 63 & 20 \\
        Trixie & 197 & 119 & 78 & 197 & 191 & 174 & 65 & 191 & 149 & 65 & 197 & 120 & 19 \\
        \bottomrule
  \end{tblr}

\end{table}

The package mapping covers 230 distinct packages and records the origin of each retrieved URL.
For 91\% of downstream and 82\% of upstream repositories, the URL was found automatically, see Fig.~\ref{fig:tracking}.
A further 3\% of downstream and 7\% of upstream repositories could be retrieved with AI assistance, reducing purely manual resolution to 2\% of upstreams.
Manual verification of all mappings shows that 5\% of packages have no downstream and 10\% no upstream repository.

While the downstreams could be determined for 141--191 packages per release, these map to only 53--63 distinct repositories, as binary packages of a source package share their repository. Notably, all Rust crates introduced with Trixie share the \texttt{debcargo-conf} monorepository, which manages their packaging in separate directories (64 directories for 65 packages). 
Most downstream repositories are on Salsa, with a few core packages managed on their developer's server (git.dpkg.org, git.hadrons.org).
Among the packages with a downstream repository, heuristic version matching succeeded for at least 99\% of them and for all packages in directories.

The upstreams, retrieved for 124--174 packages per release, map to 48--93 distinct repositories, of which GitHub accounts for 75\% in Trixie (raised by the Rust crates), but only 
about half in Bookworm and Bullseye. Other hosts include Savannah, GitLab, kernel.org and project-run servers such as Sourceware.
Among the packages with an upstream, heuristic version matching succeeded for about 86\%.
All resolved packages could be analysed, except for \texttt{login}.\footnote{
As our package mapping was verified against Trixie, where \texttt{login} was built from \texttt{util-linux}, the mapping did not match the older releases, which built it from \texttt{shadow}.
The version matching ignored the package instead of analysing the wrong repository, preventing misattributed metrics.}

As packages can share repositories, we group them into units to prevent duplicates with identical metrics and vulnerabilities. 
Each unit is a unique combination of downstream and upstream repository, and directory, if applicable.
Among affected analysis units, almost all severe vulnerabilities can be traced to upstream. One of the exceptions is \texttt{dpkg}, whose packaging repository covers the entire history.

\begin{answerbox}
\textbf{Answer to RQ1}: Nearly every SBOM package could be mapped to its repositories, including upstream repositories not linked by Debian metadata. We resolved 91\% of downstreams and 82\% of upstreams automatically. The corresponding version could be matched for at least 99\% of downstreams and about 86\% of upstreams automatically. 
Heuristics required considerable manual effort, which would recur for new SBOMs that introduce packages. %
\end{answerbox}

\subsection{Package Characteristics and Associations}

The packages in the analysed Debian SBOMs are highly heterogeneous, ranging from projects with a single developer and a handful of commits to projects with several thousand contributors and about a million commits and lines of code. 
The very small packages typically concern core elements of Debian, such as \texttt{basefiles}, which simply need no further activity, but also comprise several newer Rust crates. 
In contrast, the larger projects usually have highly popular upstream repositories with relevance beyond the specific distribution, such as \texttt{glibc}. 
While the median package in Trixie, for instance, has been developed for over 14 years by 38 developers and in half a year on average receives 26 contributions, other packages receive no commits at all or thousands in the same time frame.
Any score or threshold thus has to cover projects whose scale and dynamics differ by orders of magnitude.

\begin{figure}[htbp]
  \centering
  \input{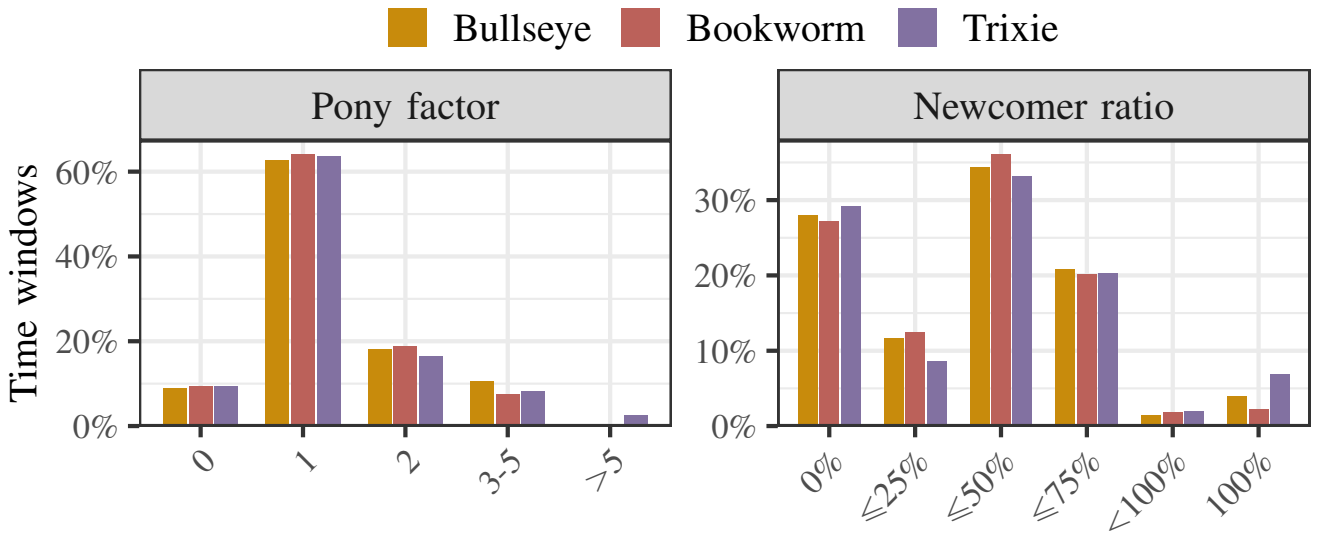}
  \vspace{-1.5em}
  \caption{Developer base dynamics in terms of pony factor and newcomer ratio over all six-month time windows of the analysed packages per Debian release.}
  \label{fig:metrics}
\end{figure}

The developer base dynamics in Fig.~\ref{fig:metrics} show that most packages depend on very few developers across releases. 
In over 60\% of time windows, a single developer authored at least half of a package's commits. Across releases, about 9\% of windows show no activity.
Nevertheless, the newcomer ratio shows that new developers join Debian projects regularly, as over two thirds of the windows have at least one newcomer. 
In less than 7\% of windows, newcomers form the entire developer base, in Trixie mainly in newly added Rust crates.
Otherwise, newcomers are active alongside longer-term developers who could supervise them, as observed by Foucault~\etal~\cite{foucault_impact_2015}.

The median corrective commit ratio varies between 14\% and 18\% across releases, indicating that the large majority of commits is not identified as a fix. 
Given the median of 26--54 commits, this suggests development goes beyond bug fixing and maintenance, even though most projects have existed for over a decade.
Relative to code size, changes remain moderate, with a median of 6--8 changed lines per function and window. 
The median cyclomatic complexity of 5--6 per function stays below the threshold of ten commonly used since McCabe~\cite{mccabe_complexity_1976}, indicating maintainable code bases across releases.

\begin{figure}[htbp]
    \centering
    \input{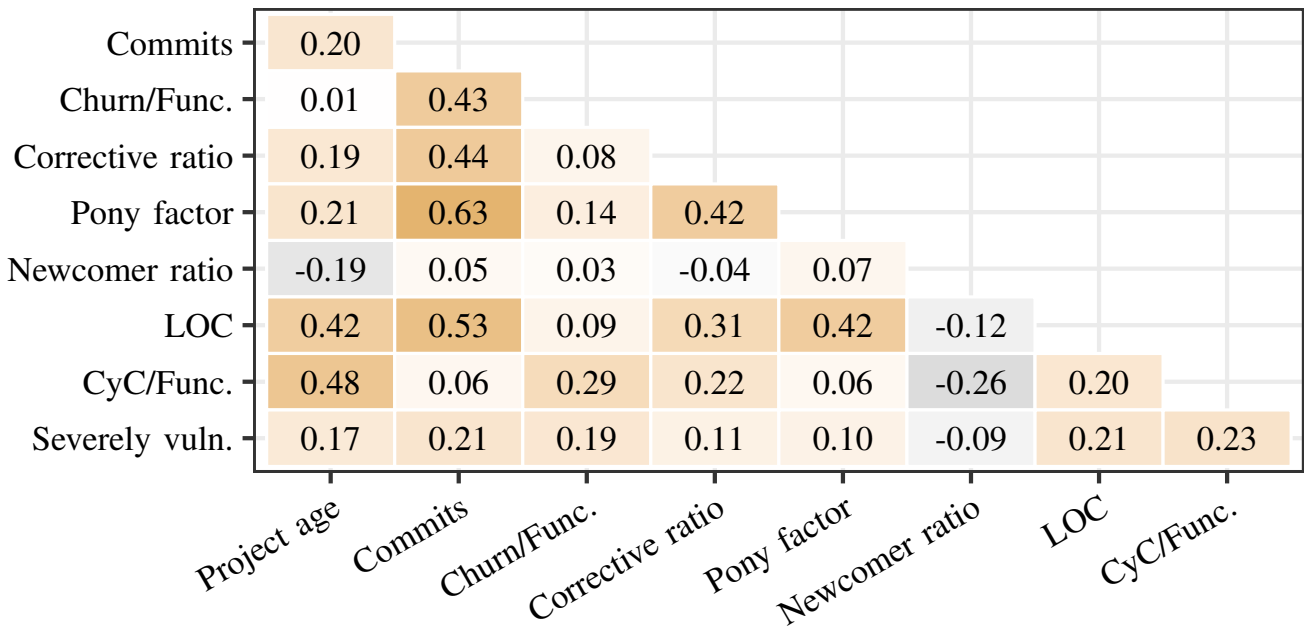}
    \vspace{-1.5em}
    \caption{Spearman's rank correlation coefficients between the project context, the selected metrics and the SBOM packages' severe vulnerability status across releases.}
    \label{fig:corr}
\end{figure}

As a first overview of associations in the SBOMs, Fig.~\ref{fig:corr} shows Spearman's rank correlation coefficients between the projects' age and commits as context, the selected repository metrics and the packages' severe vulnerability status, computed over the analysis units of all releases with the metrics averaged over time windows. 
First, activity shows a weakly positive correlation with severe vulnerabilities, indicating that packages with more commits in the two years before release may be more affected ($\rho=0.21$).
The code size ($\rho=0.21$) and cyclomatic complexity per function ($\rho=0.23$) show a similar weak positive correlation. This is consistent with the literature~\cite{iftikhar_tertiary_2024, antinyan_evaluating_2017} considering larger code bases and higher complexity as indicators for lower maintainability, which could increase the risk of introducing severe bugs and vulnerabilities.

Developer base dynamics are only very weakly correlated with vulnerabilities ($|\rho|\leq 0.1$), and their directions seem counter-intuitive at first. While a higher pony factor~\cite{canas-diaz_pony_2022}, usually a sign of resilience~\cite{jabrayilzade_bus_2022}, coincides with more vulnerabilities, the newcomer ratio, considered a risk factor for quality~\cite{rigby_quantifying_2016, foucault_impact_2015}, is very weakly negatively correlated with severe vulnerabilities.
Both observations may simply reflect project size and age, as the pony factor increases with the number of developers and commits, while newcomers concentrate in younger projects, likely with fewer known vulnerabilities. 
Overall, no metric strongly correlates with severe vulnerabilities on its own, which aligns with previous findings~\cite{zimmermann_searching_2010}. 
As intercorrelations among the selected metrics are at most moderate ($|\rho|\leq 0.42$), the metrics largely capture non-redundant aspects, which may complement each other in a combined model.

\begin{figure}[htbp]
  \centering
  \input{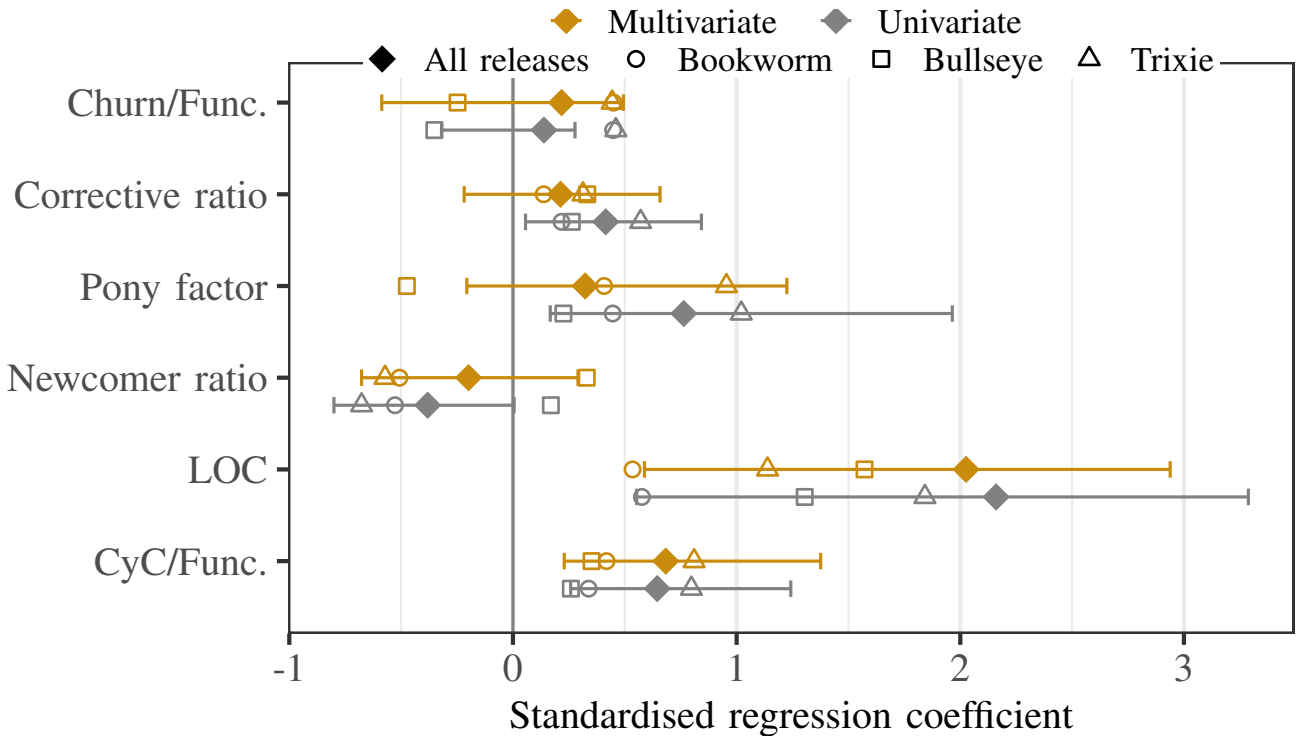}
  \vspace{-0.95em}
  \caption{Standardised logistic regression coefficients for the SBOM packages' severe vulnerability status, uni- and multivariate (package attention score). Diamonds and bars: fit on all releases with 95\% cluster-bootstrap confidence intervals; open marks: fits on each release.}
  \label{fig:attention}
\end{figure}

Fig.~\ref{fig:attention} summarises standardised logistic regression coefficients for severe vulnerabilities, obtained from the multivariate model representing the combined attention score and from univariate models of each metric. 
Code metrics consistently indicate a positive relationship with severe vulnerabilities.
LOC (CI~$[0.59, 2.94]$) and cyclomatic complexity per function (CI~$[0.23, 1.38]$) keep their sign across almost all bootstrap samples and releases, and have the strongest coefficients in the multivariate model ($\beta = 2.03$ and $\beta = 0.68$, respectively).

While confidence intervals for pony factor ($\beta=0.76$) and corrective commit ratio ($\beta=0.41$) exclude zero in the univariate model, their combination with other activity and developer base metrics reduces their coefficients in the multivariate model ($\beta=0.32$ and $\beta=0.21$, respectively), with confidence intervals including zero and the pony factor switching to a negative coefficient for Bullseye.
The effects of churn per function and newcomer ratio fluctuate across releases, indicating little contribution  beyond code metrics.

\begin{answerbox}
\textbf{Answer to RQ2a}:
Individually, several metrics show weak but consistent associations with severe vulnerabilities in correlations and univariate regression models.
Combined, activity and developer base metrics largely overlap, lose their effect or become unstable, adding little beyond each other.
Code size and complexity remain robustly associated with severe vulnerabilities across models and releases.
\end{answerbox}
\vspace{0em} %

\subsection{Evaluation of Review Prioritisation}

\begin{figure}[b]
    \vspace{-0.4em}
    \input{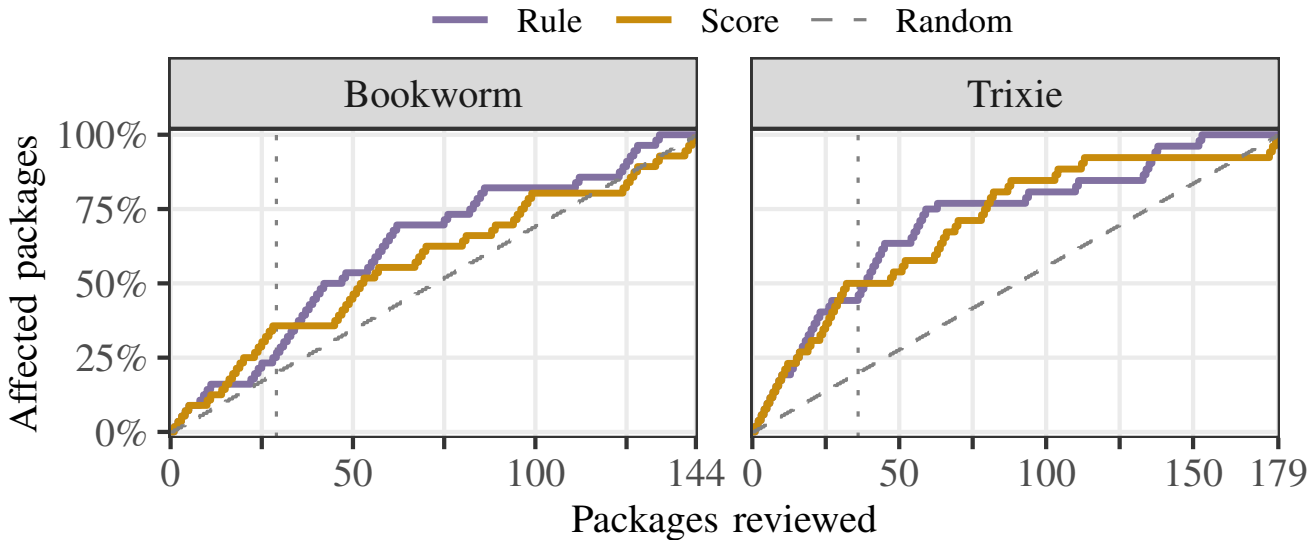}
    \vspace{-1em}
    \caption{Affected packages found after reviewing the first $k$ packages (dotted line: 20\% of packages), ranked by the attention score fitted on previous releases, by a simple rule and at random. Score and rule perform similarly.}
    \label{fig:rank}
    \vspace{-1.5pt}
\end{figure}

\begin{figure*}
  \centering
  \input{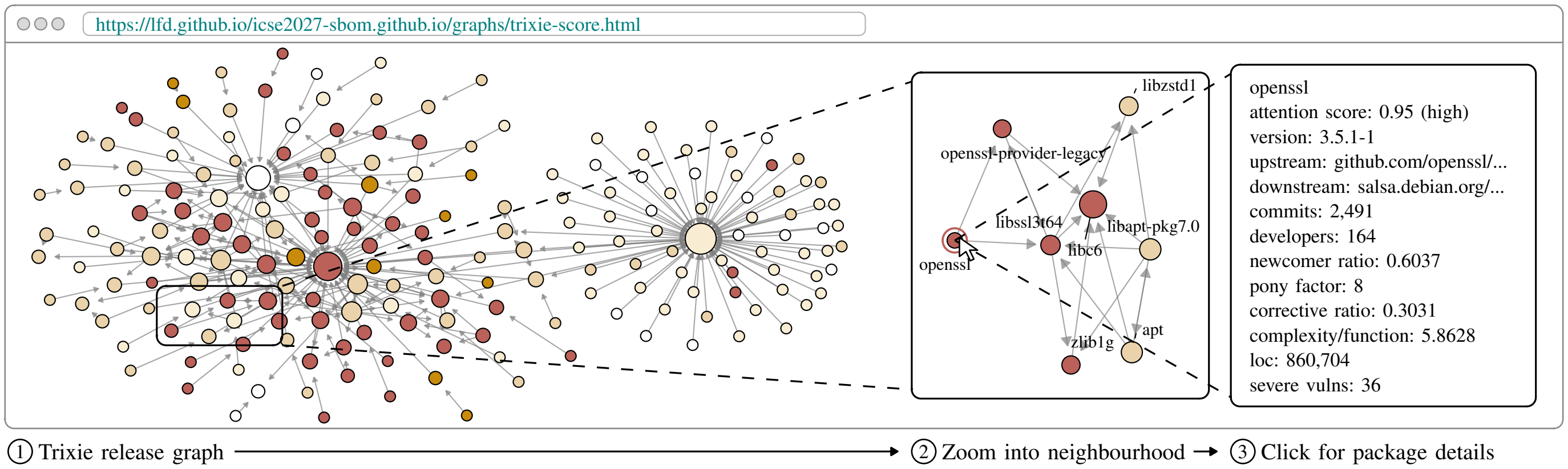}
  \vspace{-1em}
  \caption{Annotated \href{https://lfd.github.io/icse2027-sbom.github.io/graphs/trixie-score.html}{interactive dependency graph} with metrics and package attention scores based on a model fitted on two prior releases. Red nodes: packages with severe vulnerabilities in the source package; deep/medium/light yellow nodes: high/elevated/low model attention score; white nodes: unscored. Clicking a node displays package metrics during manual reviews.}
  \label{fig:network}
\end{figure*}

Fig.~\ref{fig:rank} shows how well the attention score, realistically fitted only on the preceding releases, prioritises packages for review, compared to the simple rule described in Sec.~\ref{sec:method} and a random order. 
Bullseye has no previous analysed release and serves for fitting only. 
For the review budget, we follow the 20\% cut-off of Kamei~\etal~\cite{kamei_large-scale_2013}, but measure effort in packages, the unit listed by SBOMs and analysed by our tool, as visualised by the annotated graph in Fig.~\ref{fig:network}.
As we count packages rather than repositories in this step, the 56 and 52 severely vulnerable packages in Bookworm and Trixie stem from fewer distinct analysis units, as listed in Table~\ref{tab:release-stats}.

The combined attention score performs similarly to a simple rule: 
Reviewing 29 packages in Bookworm with the attention score would find 20 of 56 severely vulnerable packages (36\%), while the rule would find 15 (27\%).
In Trixie, reviewing 36 packages with the attention score would find 26 of 52 severely vulnerable packages (50\%), while the rule would find 24 (46\%).
A random review of 20\% of the packages would find about 20\% of the severely vulnerable packages in both releases. Score and rule thus outperform random prioritisation for realistic review effort.
Beyond ranking performance, the score does not depend on a vulnerability history, which allows it to rate newly added packages that are unknown to reviewers.

\begin{answerbox}
\textbf{Answer to RQ2b}:
The combined attention score performs similarly to a simple rule based on vulnerability history and package size. Spending 20\% of the review effort on the packages prioritised by the attention score would detect 50\% (Trixie) and 36\% (Bookworm) of severely vulnerable packages, compared to 46\% and 27\% with the rule.
\end{answerbox}

\section{Discussion and Lessons Learned}

\subsection{Tracing Effort and Debian-Specific Challenges} 

Mining and analysing Debian-based SBOMs is possible, but
relied on many heuristics based on considerable manual 
effort for iterative refinement. This is likely to recur for new packages and conventions. 
Existing tools and approaches such as the OpenSSF Scorecard avoid these efforts by mostly assessing repository activity and security practices via GitHub APIs. While convenient to query, these miss Debian's packaging repositories and the 25--50\% of upstream repositories hosted elsewhere in our SBOMs.

Much of our effort stems from the diversity of conventions in the Debian ecosystem, for instance regarding the split build process, almost 40 version naming schemes, and the varying documentation of upstreams. 
Closer collaboration between the Debian community, research and industry is advisable, as promoted by the CHAOSS package metadata working group (Sec.~\ref{sec:related-work}), to document conventions and best practices, and perhaps extend reproducible builds to trace binaries back to the development history in their repositories.

Packages and repositories also do not match one-to-one, as multiple binary packages are built from the same source package and repositories. 
This relation can change across releases, for instance when a binary package moves to another source package, as in the \texttt{login} case, where our mapping failed for the older releases.
As the OSV database records Debian vulnerabilities only for source packages, additional effort is required to relate them to binary packages in SBOMs.

\subsection{Transparency Instead of Combined Scores}

Our empirical analysis of maintenance and code metrics revealed the latter as more meaningful, as only size and complexity were robustly associated with severe vulnerabilities, while activity and developer base dynamics contributed little. 
This differs from Shin~\etal~\cite{shin_evaluating_2011}, who found the opposite for individual projects. Since their study, development practices have changed considerably, for instance through AI tooling, which may inflate activity-based signals~\cite{paramitha_software_2026}.
SBOM analyses could benefit more from looking into the source code (and its history) at the packaged version, while activity metrics remain useful to identify packages depending on few developers, for instance to decide where contributions or funding are needed.

A simple rule prioritising packages by past vulnerabilities and code size performed as well as an attention score combining multiple metrics. To the best of our knowledge, extensive evaluations of combined scores that commercial tools often propose are missing; they may deserve similar scepticism.

A practitioner survey found that inaccurate SBOMs are considered better than no visibility~\cite{xia_empirical_2023}. Siemens experts and developers~\cite{Siemens:2026:personal} concur on SBOM analysis tools, as approximate indicators are preferable to no information.
Instead of a combined score, we therefore propose to focus on making each project's state transparent to developers, as the annotated graph of our tool does. While it presents each package's metrics, it leaves their interpretation to the developers, for instance to prioritise vulnerability reviews or to identify packages which need development support. Our tool can be adapted to such use cases through configurable metrics and score models.

\subsection{Limits of Metric-Based Anticipation}

Vulnerabilities can be introduced through social engineering~\cite{przymus_wolves_2025}.
In the \texttt{xz-utils} backdoor, an attacker contributed over two years to build trust before committing malicious code, and would not have counted as a newcomer, while the pony factor of one would have flagged the dependence on a single developer. Statistical models based on easily inflated contributor activity~\cite{paramitha_software_2026} and few positive vulnerability samples may miss such attacks, and tailoring indicators to individual attacks would risk overfitting. Although more costly, analysing code and build artefacts could therefore be more promising.

\section{Threats to Validity}

\subsection{Construct Validity}

We operationalise risks as severe vulnerabilities documented in the OSV database. However, mature and popular packages may receive more audits, while new, less popular packages may not have been reviewed carefully yet.
Recorded vulnerabilities may therefore partly reflect audit intensity rather than actual security.
As OSV only records Debian vulnerabilities for source packages, we attribute them to all binary packages built from the same source within a release, which may flag binary packages that do not contain affected code. 
In future work, Debian's debug symbol packages (\eg,~\texttt{libssl3t64-dbgsym}) could reduce such false positives, as their debug information records the source files each binary was compiled from. Comparing these to the files changed in fixing commits 
may reveal which binary packages contain the vulnerable code.

Some metrics are approximated for efficiency. We calculate the pony factor from authored commits rather than code ownership, and the corrective ratio relies on keywords in commit summaries, which may misclassify fixes.
Practitioners are also concerned about SBOM completeness and accuracy~\cite{stalnaker_boms_2024}.\footnote{Practitioners report a lack of consensus on which fields to populate~\cite{xia_empirical_2023} and inter-tool inconsistencies~\cite{wang_large_2026}, for instance caused by imprecise field semantics such as which entity to name as a package's supplier.} Our tool inherits such limitations from its input SBOM.

\subsection{Internal Validity}

Our pipeline relies on heuristic repository and version matching, which may yield wrong results. 
We limited this by manually verifying all repository URLs and deliberately restricted the empirical analysis to releases covered by the verified mapping. 
Version checkouts changed by each refinement of the matching heuristics were also verified manually, but correctness cannot be guaranteed in general.
Matching patterns require a careful trade-off, as broader patterns may recover missed matches, but may also introduce false positives.

Associations between metrics and vulnerabilities may be confounded, for instance, by project size and age, and do not imply causality.
As severe vulnerabilities are rare, statistical power is limited. We therefore report cluster-bootstrap confidence intervals and per-release fits alongside visualisations.

\subsection{External Validity}

The tracing coverage holds for the analysed SBOMs, and should be considered as empirical analysis context rather than a tool performance property. 
Heuristics iteratively refined on these packages may require similar effort for new packages.
As observed associations 
may differ for other systems and software ecosystems, we do not claim generalisability beyond the analysed releases, but report experiences from a specific industrial context that may inform similar projects.

\section{Conclusion}

We presented an analysis method and a tool to trace binary packages listed in Debian-based software bills of materials (SBOMs) and deployed in software-intensive systems to their packaging and upstream repositories. SBOMs are required (for technical and legal reasons) to support vulnerability management during the lifetime of a system, but, with this linkage, can provide additional socio-technical information on a whole-system level that goes beyond individual packages.

We studied code and development histories across complete systems and beyond individual components. We could, across three Debian releases, trace packaging and upstream repositories for nearly all packages.
An empirical analysis showed robust association of only code size and complexity with severe vulnerabilities, underlining the value of analysing the actual code rather than metrics derived from development history alone. A combined package attention score performed similarly to a simple rule, which raises scepticism about indicators aggregating multiple metrics into a single score.

Turning indicators into a reliable risk assessment would require more releases and packages annotated with vulnerabilities and causes, followed by large-scale analyses of further metrics. Suitable metrics should be jointly identified by the Debian community, researchers and practitioners.
Meanwhile, instead of anticipating vulnerabilities, we suggest that SBOM consumption tools can better support practitioners by making package characteristics transparent for manual review, giving SBOMs a practical use beyond compliance. Our reproduction package provides the tool to support such efforts.

\vspace{1em}

{\footnotesize\noindent\textbf{Data Availability}
Interactive graphs and the metrics catalogue are available on our \href{https://lfd.github.io/icse2027-sbom.github.io/}{supplementary website};
tool, verified package mapping, reproduction scripts and a Docker environment are on our \href{https://github.com/lfd/icse2027-sbom}{GitHub repository} (an archived version with data will follow on Zenodo) for reproducibility~\cite{Mauerer:2023} and reuse.\par}

{\footnotesize\noindent\textbf{Acknowledgements}
We thank Denis Bucher for his support in refining the repository tracing pipeline. WM and NH acknowledge support by the Hightech Agenda of the Free State of Bavaria. Generative AI (Claude Opus) assisted in language editing and parts of the code implementation; all outputs were reviewed, adjusted and verified by the authors. \par}

\bibliographystyle{IEEEtran}
\bibliography{references}

\end{document}